\newif\ifJFMmodern
\newif\ifJFMlegacy
\IfFileExists{JFM-FLM_Au.cls}{%
    \JFMmoderntrue\documentclass{JFM-FLM_Au}%

}{\IfFileExists{jfm.cls}{%
  \JFMlegacytrue\documentclass[lineno]{jfm}%
}{\documentclass[11pt]{article}}}
\usepackage{amsmath,amssymb,bm,mathtools,booktabs,graphicx}
\ifJFMmodern\else\ifJFMlegacy\else
  \usepackage[a4paper,margin=25mm]{geometry}
  \usepackage{newtxtext,newtxmath}
  \usepackage[round,authoryear]{natbib}
  \usepackage[font=small,labelfont=bf]{caption}
  \usepackage{fancyhdr}
\fi\fi
\usepackage{natbib}
\usepackage{placeins}
\usepackage{hyperref}
\hypersetup{colorlinks=true,linkcolor=black,citecolor=black,urlcolor=black}
\numberwithin{equation}{section}
\newcommand{\mdif}{\,\mathrm{d}}
\newcommand{\miunit}{\mathrm{i}}
\newcommand{\Hilb}{\mathcal H}
\newcommand{\mavg}[1]{\left\langle #1\right\rangle}
\newcommand{\msgn}{\operatorname{sgn}}
\newcommand{\Clausen}{\operatorname{Cl}_2}
\providecommand{\Rey}{\mathit{Re}}
\providecommand{\Pran}{\mathit{Pr}}

\ifdefined\upi\else
  \IfFileExists{upgreek.sty}{\usepackage{upgreek}\providecommand{\upi}{\uppi}}{\providecommand{\upi}{\pi}}
\fi
\title{Equilibrium shapes of travelling ice scallops:
a periodic Riemann--Hilbert theory}
\ifJFMmodern
  \lefttitle{R.-Q. Wang}
  \righttitle{Equilibrium shapes of travelling ice scallops}
  \author{Ruo-Qian Wang\aff{1}}
  \affiliation{\aff{1}Department of Civil and Environmental Engineering,
    Rutgers, The State University of New Jersey, Piscataway, NJ 08854, USA}
  \corresau{Ruo-Qian Wang, rq.wang@rutgers.edu}
\else\ifJFMlegacy
  \author{Ruo-Qian Wang\aff{1}\corresp{\email{rq.wang@rutgers.edu}}}
  \affiliation{\aff{1}Department of Civil and Environmental Engineering,
    Rutgers, The State University of New Jersey, Piscataway, NJ 08854, USA}
\else
  \author{Ruo-Qian Wang\\[0.4em]
    \small Department of Civil and Environmental Engineering\\
    \small Rutgers, The State University of New Jersey\\
    \small Piscataway, NJ 08854, USA\\[0.3em]
    \small Correspondence: rq.wang@rutgers.edu}
  \date{}
\fi\fi
\begin{document}
\maketitle

\begin{abstract}
Mature ice scallops can migrate downstream while receding at a constant mean rate and preserving their shape. We investigate how this equilibrium morphology constrains interfacial melting by formulating a periodic Riemann--Hilbert problem coupling the Stefan condition to an outer potential flow. Explicit small-slope and finite-slope solutions are obtained for prescribed thermal forcing, the latter for a transfer law linear in the outer speed at fixed potential age. The travelling-wave kinematics require the integrated melting deficit on the lee face to balance the excess on the rising face. Attached-flow models fail to reproduce the observed lee-steepened morphology, whereas a reduced separation model at the measured recession-to-migration ratio decreases the elevation-profile root-mean-square error by 65--78\% for two thermal regularisations, without fitting the relief. Nevertheless, it places the melting maximum too close to reattachment. The kinematic relation attenuates high-wavenumber melt-rate errors in elevation, explaining why agreement in shape is a weaker test than agreement in local melting. An inverse conformal reconstruction of seven successive experimental profiles requires projected net-flux fluctuations of 51--55\% of the mean. For prescribed potential-coordinate forcing, positive normalised convolution cannot increase relief, and a pure delay merely translates the solution. Coupled relaxation calculations likewise expose a trade-off between correcting the melting phase and preserving the geometry. These findings identify the redistribution of melting between the two faces as a key constraint on equilibrium morphology and distinguish this integral requirement from the unresolved local thermal response.

\end{abstract}

\section{Introduction}\label{sec:intro}
Flow over an ablating boundary can generate surface roughness through a feedback between the geometry of the boundary and the spatial distribution of material removal. Examples include ripples and scallops on melting ice, scallops on dissolving cave walls and sediment bedforms \citep{Curl1966,BlumbergCurl1974,Thomas1979,Gilpin1980,Charru2013}. Unlike prescribed roughness, these structures evolve in response to the flow that they modify. Once developed, they can substantially affect flow resistance, turbulent mixing and interfacial heat or mass transfer \citep{Gilpin1980,Bushuk2019}.

Modelling such interfaces is difficult because the outer flow responds nonlocally to topography, whereas near-wall transport depends on viscous and turbulent processes, including flow separation. Moreover, the time scales of fluid motion and interface evolution differ markedly: for a scallop of wavelength $0.1\,\mathrm{m}$ in a current of order $1\,\mathrm{m\,s^{-1}}$, the advective time scale is approximately $0.1\,\mathrm{s}$, whereas morphological development and adjustment take tens of minutes to hours \citep{Bushuk2019}. Although instability analyses and direct numerical simulations have clarified the onset and development of ice roughness \citep{Gilpin1980,Hanratty1981,Claudin2017,Couston2021,Perissutti2024,Perissutti2025}, the finite-amplitude equilibrium shape remains a distinct theoretical problem.

Despite the complexity of the flow, the experiments of \citet{Bushuk2019} reveal a striking regularity: after scallops attain equilibrium, successive along-flow profiles approximately collapse in a frame translating downstream and receding vertically. Thus, the morphology evolves on a much longer time scale than the turbulent flow and, in this frame, can become approximately stationary. Such a state requires differential, rather than uniform, melting. The observed shape preservation suggests that one may obtain a theoretical description of the morphology without explicitly resolving the turbulent boundary layer.

The present analysis is motivated by the Riemann--Hilbert (RH) formulation of \citet{Moore2017} for isolated bodies undergoing dissolution, melting and erosion. Whereas that work concerns shape evolution under shrinkage, here the boundary is spatially periodic and preserves its scale while translating and receding. Combining analyticity of the outer potential flow with the interfacial energy balance permits both a forward problem, in which a thermal law determines the shape, and an inverse problem, in which the shape constrains the required net heat flux.

The principal challenge for the forward problem is flow separation. Measurements by \citet{Bushuk2019} show a recirculating region in the scallop trough and a downstream displacement of the maxima of shear production, turbulent kinetic energy and melting. The transfer response thus depends on transport history as well as on local velocity. Related nonlocal effects arise in sediment transport, where the hydrodynamic response to topography competes with the spatial adjustment of particle flux \citep{Fourriere2010,Charru2013}; nonlinear models of cave scallops also incorporate separation \citep{Fowler2025}. In contrast to theories of instability and nonlinear development, we use the observed shape-preserving motion to formulate a conditional free-boundary problem. The novelty is the periodic forward and inverse RH relation and the constraints it places on thermal forcing, rather than the introduction of separation itself.

Specifically, three questions are addressed. First, can the equilibrium shape be determined analytically for a prescribed thermal response? Second, can a reduced description of crest separation account for the observed relief and fore--aft asymmetry? Third, what distribution of net melting is required by the observed shape, and can passive nonlocal redistribution of the modelled thermal forcing correct discrepancies in local melting? Throughout, the wavelength and the ratio of recession to migration velocities are prescribed: the problem is the shape of an equilibrium wave, not the selection of its wavelength or migration speed.

The travelling-wave formulation and experimental reference cases are introduced in \S\,\ref{sec:form}. Sections~\ref{sec:linear} and \ref{sec:exact} develop the small-slope and finite-slope RH solutions. The reduced separation model is introduced in \S\,\ref{sec:separation} and assessed against experiments in \S\,\ref{sec:comparison}. The limitations of passive thermal redistribution are examined in \S\,\ref{sec:relax}, followed by discussion and conclusions.

\section{Travelling-wave formulation}\label{sec:form}
\subsection{Stefan condition and exact kinematics}
\begin{figure}[!htbp]
    \centering
    \includegraphics[width=0.94\linewidth]{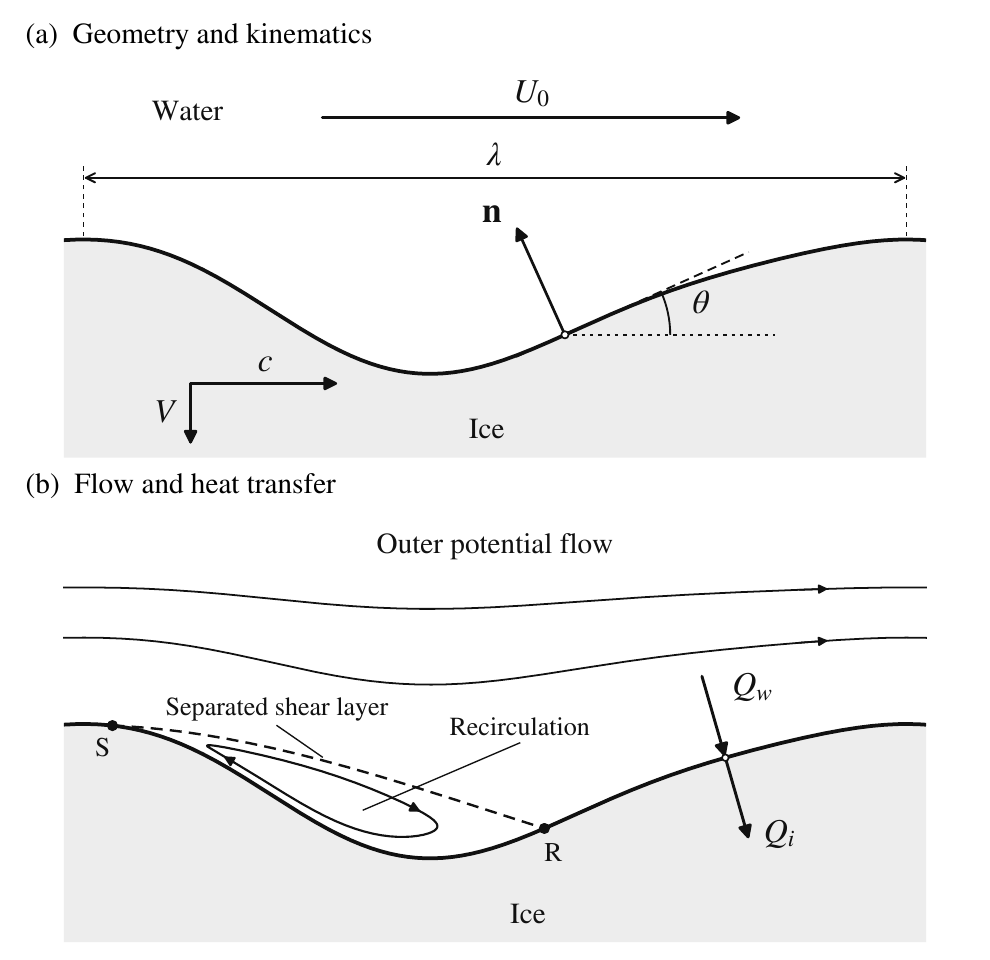}
    \caption{Travelling ice scallop. (a) Periodic interface of wavelength $\lambda$, with outer velocity $U_0$, downstream migration speed $c$, vertical recession speed $V$, tangent angle $\theta$ and unit normal $\bm n$ into the water. (b) Schematic separated flow between separation (S) and reattachment (R), and the water-side and ice-side fluxes $Q_w$ and $Q_i$ entering the Stefan condition. Flow structures are schematic. Figure prepared with AI-assisted scripting.}
    \label{fig:geometry}
\end{figure}

Let water occupy $y>\eta(x,t)$ and ice $y<\eta(x,t)$, with an outer stream of speed $U_0$ in the positive $x$ direction. We restrict attention to a graph which translates at speed $c>0$ and recedes vertically at speed $V>0$. With wavelength $\lambda$ and a dimensionless periodic function $H$,
\begin{equation}
 \eta(x,t)=\lambda H(q)-Vt,\qquad q=\frac{x-ct}{\lambda},\qquad H(q+1)=H(q).
 \label{eq:shapeansatz}
\end{equation}
Define the local tangent angle $\theta$ by $s=H_q=\tan\theta$, the normal into the liquid by $\bm n=(-s,1)/(1+s^2)^{1/2}$, and the positive vertical melt rate by $M=-\partial_t\eta$. The normal recession speed $m_n$ is then
\begin{equation}
 M=V+cs,\qquad m_n=\frac{V+cs}{\sqrt{1+s^2}}=c(\mu\cos\theta+\sin\theta),\qquad
 \mu=\frac Vc=\tan\varphi.
 \label{eq:kin}
\end{equation}
Here $\varphi$ is the positive angle between the horizontal and the path of a crest as it recedes. Periodicity gives $\mavg{s}_q=0$, where $\mavg{\cdot}_q=\int_0^1(\cdot)\mdif q$. Consequently $\mavg{M}_q=V$ exactly. These kinematic relations hold at finite slope, independently of the thermal closure. The geometry and sign conventions are defined in figure~\ref{fig:geometry}.

The local Stefan condition is
\begin{equation}
 \rho_i L_f m_n=Q_w-Q_i,
 \label{eq:stefan}
\end{equation}
where $L_f$ and $\rho_i$ are the latent heat and density of ice, $Q_w$ is the water-to-interface heat flux, and $Q_i$ is the heat conducted from the interface into the ice. Fluxes are measured per unit interfacial area. We neglect $Q_i$ in the forward one-phase models of \S\S\,\ref{sec:linear}--\ref{sec:separation}; the exact kinematic and inverse constraints, however, concern the net flux $Q_w-Q_i$ and do not require this approximation. Ice-side conduction may be appreciable in refrigerated-bed experiments, particularly experiment 4 of \citet{Bushuk2019} (see table~\ref{tab:experiments}). Its effect on linear stability is discussed in appendix~\ref{sec:phase}. The morphological velocities are small relative to $U_0$; a quasi-steady outer flow is used on the frozen instantaneous geometry. Buoyancy, salinity, density-change-driven transpiration and finite-depth effects are neglected in this idealisation.

The exact travelling-wave condition imposes a model-independent constraint on the phase of \emph{vertical} melt-rate harmonics. For $n\ne0$,
\begin{equation}
 \frac{M_n}{V}=\frac{2\upi\miunit n}{\mu}H_n .
 \label{eq:phase}
\end{equation}
In the convention $\exp(2\upi\miunit n q)$, each positive-wavenumber component of $M$ leads its elevation counterpart by $\upi/2$. For a sinusoidal interface the maximum melt rate therefore lies three-quarters of a wavelength downstream of the preceding crest. This peak separation need not hold for asymmetric profiles, and the normal melt flux has an additional geometric factor at finite slope.

\subsection{Integral constraints on the two faces}\label{sec:faceconstraint}
An integral counterpart of the phase relation connects morphology to the redistribution of melting. Place the crest at $q=0$, the adjacent trough at $q=q_t$, and the next crest at $q=1$, and write $d_h=\Delta/\lambda=H(0)-H(q_t)$ for the dimensionless relief. Define $\mathcal M=M/V$. Integration of \eqref{eq:kin} over the descending (lee) and ascending faces gives
\begin{equation}
 \int_0^{q_t}(1-\mathcal M)\mdif q
 =\int_{q_t}^{1}(\mathcal M-1)\mdif q
 =\frac{d_h}{\mu}.
 \label{eq:facebalance}
\end{equation}
Thus the net melting deficit on the lee face must equal the excess on the rising face. The mean normalised vertical melt rates on the two faces are, exactly,
\begin{equation}
 \overline{\mathcal M}_{\mathrm{lee}}=1-\frac{d_h}{\mu q_t},\qquad
 \overline{\mathcal M}_{\mathrm{rise}}=1+\frac{d_h}{\mu(1-q_t)}.
 \label{eq:facemeans}
\end{equation}
A shorter lee face therefore requires a stronger mean deficit for the same relief and recession-to-migration ratio. If net melting is everywhere positive, the first relation also requires $d_h<\mu q_t$, a necessary geometric bound independent of the thermal closure. Applying the Cauchy--Schwarz inequality on each face separately gives
\begin{equation}
 \|\mathcal M-1\|_2\geq \frac{d_h}{\mu\sqrt{q_t(1-q_t)}} .
 \label{eq:facebound}
\end{equation}
The norm is taken over one wavelength. Equality requires a constant slope on each face, so a smooth, nontrivial scallop requires a larger fluctuation. These constraints concern net vertical melting, not water-side heat flux alone. They show that relief and asymmetry are linked through the redistribution of melting, while leaving the location and magnitude of local extrema undetermined.

\subsection{A periodic potential-flow relation}
The liquid outside the near-wall region is approximated as inviscid and irrotational, with uniform flow far from the interface. To first order in the wall slope, the boundary condition for the disturbance potential $\Phi'$ on the mean wall $y=0$ is $\partial_y\Phi'=U_0\partial_x\eta$. A Fourier component $\hat\eta_k\exp(\miunit kx)$ gives
\begin{equation}
 \widehat{\Phi'}(k,y)=-\miunit U_0\msgn(k)\hat\eta_k\mathrm{e}^{-|k|y},\qquad
 \frac{\widehat{U_e'}}{U_0}=|k|\hat\eta_k .
 \label{eq:potential}
\end{equation}
The outer stream accelerates over the crest. In the periodic variable $q$, introduce the Hilbert transform
\begin{equation}
 \Hilb_q\mathrm{e}^{2\upi\miunit n q}=-\miunit\msgn(n)\mathrm{e}^{2\upi\miunit n q},\qquad \Hilb_q 1=0.
 \label{eq:hilbertdef}
\end{equation}
With $\Lambda=\log(U_e/U_0)$, the small-slope relation is $\Lambda=\Hilb_q s+O(s^2)$, since $\Hilb_q\partial_q H$ has symbol $2\upi|n|$. This is the attached-flow outer response, not the wall-shear response of a turbulent boundary layer. We allow a residual $\psi_v$ when representing coherent vortical motion or departure from potential flow, writing $\Lambda=\Hilb_q\theta+\psi_v$ to leading order. The exact attached-flow Hilbert relation is obtained in \S\,\ref{sec:exact} in the velocity-potential coordinate; it is not exact in the physical coordinate $q$.

\subsection{The local transfer closure and reduction}
For the local model we write
\begin{equation}
 m_n=K U_e^a (\lambda\ell)^{-b},\qquad a>0,\quad b\geq 0,
 \label{eq:law}
\end{equation}
where $K$ includes the fluid properties, thermal driving and latent heat, and $\ell$ is a dimensionless thermal age (a measure of distance from a renewal point). Examples of the exponents are $(a,b)=(1/2,1/2)$ for a laminar flat-plate boundary layer, $(2/3,1/3)$ as a dimensional extrapolation of the Reynolds-number scaling for separated-flow transfer of \citet{Richardson1963}, and $(4/5,1/5)$ for a conventional turbulent flat-plate correlation. These exponent pairs are alternative scaling assumptions; in particular, a bulk Nusselt-number scaling does not determine the local flux within a recirculating region.

Taking the logarithm of \eqref{eq:kin} and \eqref{eq:law} yields a scalar boundary equation,
\begin{equation}
 \Hilb_q\theta-\frac1a\log(\mu\cos\theta+\sin\theta)
 =\frac ba\log\ell-\psi_v+C,
 \label{eq:RHlocal}
\end{equation}
with $C=a^{-1}\log(c\lambda^b/(K U_0^a))$. This expression uses the first-order Hilbert relation in $q$ and hence is not a fully nonlinear free-boundary equation in physical space. The constant is determined by periodicity, $\int_0^1\tan\theta\mdif q=0$. Positivity of the melt rate requires $s>-\mu$ for $c>0$; moreover $m_n\leq c\sqrt{1+\mu^2}$ from \eqref{eq:kin}. These restrictions are independent of the heat law. The magnitude of $K$ sets the dimensional speeds, but does not enter the dimensionless shape at fixed $\mu$ and prescribed dimensionless closure (\S\,\ref{sec:scaling}). We first prescribe thermal age and obtain the attached shape in physical space (\S\,\ref{sec:linear}) and then solve a special transfer law exactly in potential space (\S\,\ref{sec:exact}). Neither attached problem describes the recirculating flow. In \S\,\ref{sec:separation}, a separate approximate closure for vertical melting includes crest sheltering and feedback of the dividing streamline on the outer velocity.

\subsection{Experimental reference cases}\label{sec:experiments}
We use the measurements of \citet{Bushuk2019}, obtained in a refrigerated recirculating freshwater flume with an approximately 0.3 m flow depth and initially flat ice of thickness 10--15 cm. The water temperature, flow speed and temperature of the refrigerated plate were controlled, and successive interface profiles and particle image velocimetry (PIV) measurements were obtained. The four cases are summarised in table~\ref{tab:experiments}.

\begin{table}
    \centering
    \begin{tabular}{lccclc}
        \hline
        Experiment &
        $U_0$ &
        $T_b$ &
        Bed angle &
        Morphological regime &
        $\varphi$ \\
        &
        ($\mathrm{m\,s^{-1}}$) &
        ($^\circ$C) &
        (deg.) &
        &
        (deg.) \\
        \hline
        1a & 1.00 & $-3.9$  & 0.7 & Equilibrium & 40 \\
        2  & 0.85 & $-3.9$  & 0.5 & Developing  & 41 \\
        1b & 0.16 & $-3.9$  & 0.0 & Adjusting   & 15 \\
        4  & 0.98 & $-28.9$ & 0.3 & Equilibrium &
        $\approx 48^{*}$ \\
        \hline
    \end{tabular}
    \caption{Experimental reference cases from \citet{Bushuk2019}. Here $T_b$ is the refrigerated-plate temperature; the water temperature was $0.6\,^\circ$C in all cases. Angles for experiments 1a, 2 and 1b are reported crest-path angles; the asterisk denotes an estimate from their figure 10.}

    \label{tab:experiments}
\end{table}

Experiment 1a is the principal equilibrium benchmark: profiles approximately collapse after migration and recession are removed. Experiment 2 captures growth from nearly flat ice, whereas experiment 1b follows the reduction in flow speed in experiment 1a at 495 min. These two cases are used to illustrate departures from equilibrium rather than to validate transient predictions. Experiment 4, with a much colder substrate, provides additional information on relief and the separated-flow structure. Its crest-path angle is estimated here from successive partial profiles and is consequently less certain than the reported values.

All comparisons use published profiles, not raw PIV fields. Digitisation, numerical analysis and figure preparation employed Python scripts developed with assistance from ChatGPT (OpenAI; see acknowledgements). The processing and numerical procedures are described in \S\,\ref{sec:comparison} and appendix~\ref{app:checks}.

\section{The analytical small-slope solution}\label{sec:linear}
\subsection{Fourier resolvent and inverse forcing}
Expand \eqref{eq:RHlocal} for $|s|\ll 1$ and $|s|/\mu\ll1$. Subtracting the mean gives
\begin{equation}
 (\Hilb_q-\beta I)s=F,\qquad
 \beta=\frac{1}{a\mu},\qquad F=\frac ba\big(\log\ell-\mavg{\log\ell}_q\big)
      -\big(\psi_v-\mavg{\psi_v}_q\big).
 \label{eq:linear}
\end{equation}
For real zero-mean functions, $\Hilb_q^2=-I$ and $\Hilb_q$ is skew-adjoint. The operator has no zero eigenvalue for real $\beta$. The unique periodic zero-mean slope is
\begin{equation}
 \boxed{\quad s=-\frac{\Hilb_q F+\beta F}{1+\beta^2},\qquad
 H_n=\frac{F_n}{2\upi\miunit n(-\miunit\msgn n-\beta)},\quad n\neq0 .\quad}
 \label{eq:resolvent}
\end{equation}
The vertical origin $H_0$ is immaterial. In particular $\|s\|_2=\|F\|_2/(1+\beta^2)^{1/2}$, where $\|\cdot\|_2$ is over one period. The slope norm increases with $\mu$ at fixed $F$, and the elevation response attenuates each forcing harmonic by an additional factor $1/|n|$. Uniform thermal age and zero vortical correction give only the flat equilibrium; this does not by itself establish linear stability.

An equally useful form is the inverse map from the profile to the required forcing,
\begin{equation}
 F_n=2\upi\big(|n|-\miunit n\beta\big)H_n,
 \qquad n\ne0.
 \label{eq:inverse}
\end{equation}
Equivalently, if $R= a(\psi_v-\mavg{\psi_v}_q)-b(\log\ell-\mavg{\log\ell}_q)$ denotes the non-potential part of the logarithmic melt response (with its mean removed),
\begin{equation}
 R_n=2\upi\left(-a|n|+\frac{\miunit n}{\mu}\right) H_n .
 \label{eq:residual}
\end{equation}
This separates two requirements of a translating wave. The in-phase negative component must cancel the attached-flow enhancement associated with positive elevation, while the quadrature component supplies the melting distribution required for downstream propagation. Increasing the strength of the mean heat transfer alone cannot supply either component. This inverse relation is applicable as a diagnostic for a measured or computed profile: it specifies the net missing scalar-transfer response, rather than assigning it prematurely to a particular turbulence mechanism.

For example, if $F=A\cos(2\upi q)$, the corresponding sinusoidal slope is
\begin{equation}
 s=-\frac{A(\beta\cos(2\upi q)+\sin(2\upi q))}{1+\beta^2},\qquad
 \frac{\Delta}{\lambda}=\frac{|A|}{\upi\sqrt{1+\beta^2}},
 \label{eq:one}
\end{equation}
where $\Delta$ is the crest-to-trough relief. A single Fourier mode has no fore--aft asymmetry. An asymmetric shape requires higher harmonics or a discontinuity in the slope. At fixed $F$, the phase of the response is set by $\beta$; changing the normalisation of $K$ has no influence on that phase.

\subsection{An explicit thermal-reset solution}
A renewal of the thermal boundary layer once per period motivates a non-uniform thermal age. A convenient analytically solvable surrogate is a periodic chord distance from the reset point, $\ell=2\sin(\xi/2)$, $\xi=2\upi q\in(0,2\upi)$. It is symmetric about the midpoint between resets, unlike the literal distance travelled after an upstream reset. With $\psi_v=0$, the forcing is $F=(b/a)\log(2\sin(\xi/2))$. The forcing factor $b/a$ is prescribed by the transfer law. The Fourier identity
\begin{equation}
 \log(2\sin(\xi/2))=-\sum_{n=1}^{\infty}\frac{\cos n\xi}{n},\qquad
 \Hilb_q\log(2\sin(\xi/2))=-\frac{\upi-\xi}{2},
 \label{eq:fourierlog}
\end{equation}
leads to the closed form
\begin{align}
 s(\xi)&=\frac{b/a}{1+\beta^2}
 \left[\frac{\upi-\xi}{2}-\beta\log(2\sin(\xi/2))\right],\label{eq:closedSlope}\\
 H(\xi)&=H_0+\frac{b/a}{2\upi(1+\beta^2)}
 \left[\frac{\upi\xi}{2}-\frac{\xi^2}{4}+\beta\Clausen(\xi)\right],\label{eq:closedH}
\end{align}
where $\Clausen(\xi)=\sum_{n\geq1}\sin(n\xi)/n^2$ is the Clausen function. The singular slope is integrable, but its magnitude ultimately violates the small-slope assumptions and cannot represent a physical melt-rate singularity. To compare regular profiles we set
\begin{equation}
 \ell_\varepsilon=\left(4\sin^2(\xi/2)+\varepsilon^2\right)^{1/2}.
 \label{eq:eps}
\end{equation}
The cut-off $\varepsilon$ is dimensionless in the angular coordinate $\xi$ and controls a thermal renewal length of order $\varepsilon\lambda/(2\upi)$. Its value is not fixed by the theory. A one-sided surrogate has $\ell=\xi+\varepsilon$ between resets, with a jump on periodic continuation. It is used only to assess the sensitivity of the linear response to the directionality of thermal history.

\begin{figure}[!htbp]
\centering\includegraphics[width=\linewidth]{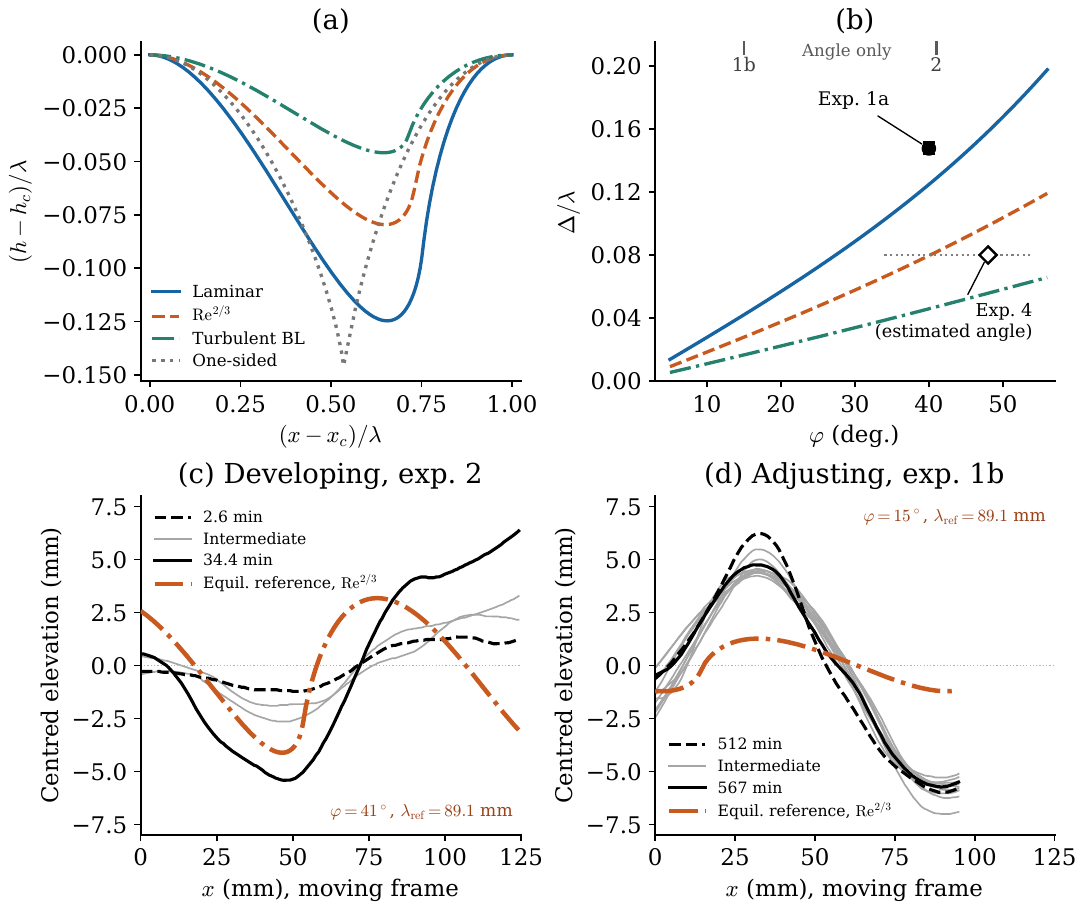}
\caption{Small-slope solutions and experimental regimes. (a) Crest-aligned profiles at $\varphi=40^\circ$ and $\varepsilon=0.02$. (b) Relief versus $\varphi$ for the symmetric-reset laws; circle, experiment 1a (range over seven traces); diamond, experiment 4 (estimated angle, with the range of estimates indicated by the dotted interval). Top ticks denote the reported angles of experiments 1b and 2. (c,d) Moving-frame profiles from figure 3(i,o) of \citet{Bushuk2019}: dashed and solid black lines, first and last profiles; grey, intermediate profiles; orange dash-dotted line, conditional equilibrium reference for $(a,b)=(2/3,1/3)$ and $\varepsilon=0.02$. The common reference wavelength is 89.1 mm. The alignment and limitations of these comparisons are described in \S\,\ref{sec:transient}. Figure prepared with AI-assisted scripting.}

\label{fig:linear}
\end{figure}

\begin{table}
\centering\small

\begin{tabular}{lcccccc}
\toprule
Thermal age and law & $a$ & $b$ & $\Delta/\lambda$ & $q_t$ & $q_{\min}$ & $q_{\max}$ \\
\midrule
Symmetric, laminar & $1/2$ & $1/2$ & 0.125 & 0.66 & 0.38 & 0.75\\
Symmetric, $\Rey^{2/3}$ & $2/3$ & $1/3$ & 0.080 & 0.65 & 0.39 & 0.73\\
Symmetric, turbulent & $4/5$ & $1/5$ & 0.046 & 0.65 & 0.40 & 0.71\\
One-sided, laminar & $1/2$ & $1/2$ & 0.146 & 0.53 & 0.53 & 0.54\\
\bottomrule
\end{tabular}
\caption{Small-slope model at $\varphi=40^\circ$ and $\varepsilon=0.02$. The positions $q_t,q_{\min},q_{\max}$ are relative to the crest, for the trough and the minimum and maximum vertical melt rate. The solutions use the prescribed exponent ratio, not a fitted amplitude. The singular one-sided reset localises both extreme slopes within the grid-scale neighbourhood of the reset; their positions should not be taken literally.}
\label{tab:linear}
\end{table}

Figure~\ref{fig:linear}(a,b) and table~\ref{tab:linear} show that the transfer law affects both relief and asymmetry. At the measured $\varphi=40^\circ$, the symmetric-reset solutions have $\Delta/\lambda=0.046$--0.125, below the experimental range 0.144--0.151 for experiment 1a. More importantly, their troughs lie near $q=0.65$, with a steeper rising face, opposite to the observed morphology. The one-sided laminar reset gives similar relief to the experiment (0.146) but concentrates large slopes near the reset, where the linearised model can even give negative melting. Thus neither relief alone nor a nominally appropriate bulk transfer exponent is sufficient to identify the local thermal response.

Experiment 4 provides a secondary reference with reported relief 0.08. Registration of the partial profiles at 151 and 247 min in figure 10(a,e) of \citet{Bushuk2019} gives approximate speeds $c=0.159$ and $V=0.176\,\mathrm{mm\,min^{-1}}$, hence $\varphi\simeq48^\circ$. Estimates from other pairs range from approximately $34^\circ$ to $54^\circ$ (figure~\ref{fig:linear}(b)). These are sensitivity estimates, not a confidence interval. In view of this uncertainty and the substantially colder bed, we do not use this case as a second quantitative validation of the one-phase shape model.

\subsection{Comparison with developing and adjusting scallops}\label{sec:transient}
Outside equilibrium the morphology introduces an additional kinematic term. With a fixed reference wavelength, $q=(x-\int^t c(t')\mdif t')/\lambda$ and $\eta=\lambda H(q,t)-\int^t V(t')\mdif t'$, the vertical melting rate becomes
\begin{equation}
 M=V+cH_q-\lambda\left.\frac{\partial H}{\partial t}\right|_q.
 \label{eq:transient_kinematics}
\end{equation}
Here $V$ is the recession speed of the chosen frame. In a developing interface, the vertical motion of a crest also includes its change in elevation within that frame; the measured crest-path angle need not equal $\tan^{-1}(V/c)$. We therefore use the reported angles as indicative inputs to conditional equilibrium reference solutions, not as exact equilibrium kinematics for these cases.

In experiment 2, despite a reported angle of $41^\circ$, close to the $40^\circ$ of experiment 1a, the moving-frame elevation range grows from 2.6 to 11.8 mm over 2.6--34.4 min (figure~\ref{fig:linear}(c); common window 124 mm). For the symmetric-reset law with $(a,b)=(2/3,1/3)$, the equilibrium reliefs at these angles are 0.082 and 0.080, respectively. By contrast, after the decrease in flow speed in experiment 1b, the reported angle is $15^\circ$, and the conditional relief is 0.028, about 65\% smaller than at $40^\circ$. The measured elevation range decreases overall from 12.2 to 10.5 mm over 512--567 min (figure~\ref{fig:linear}(d); common window 95 mm), but remains substantially larger than the theoretical reference.

In both panels the reference wavelength is 89.1 mm, taken from experiment 1a, giving dimensional equilibrium reliefs of 7.3 and 2.5 mm for experiments 2 and 1b, respectively. The former wavelength is illustrative; the latter is physically motivated by the preceding flow regime. The reference trough in (c) is aligned with the final measured trough, and the crest in (d) with the first measured crest; all profiles are centred over their common observation window. Consecutive crests cannot consistently be resolved, so no instantaneous full-period relief is assigned to these experiments. Although the adjustment is qualitatively consistent with a decrease in conditional equilibrium relief, neither transient is predicted by the attached-flow equilibrium model. This motivates restricting the subsequent quantitative shape comparison to experiment 1a.

\section{An exact finite-slope Riemann--Hilbert problem}\label{sec:exact}
\subsection{Conformal coordinate and general boundary equation}
To obtain an exact finite-slope relation for attached potential flow, let $w=\Phi+\miunit\Psi$ be the complex potential, with $\Psi=0$ on the interface, and $z=x+\miunit y$ the physical coordinate. Assume the outer flow has no stagnation or separation on the wall and admits a conformal map from the upper half-plane in $w$. Set
\begin{equation}
 W=\frac{w}{U_0\lambda},\qquad p=\operatorname{Re} W,\qquad Z=\frac{z}{\lambda}=X+\miunit Y,
 \qquad Z(W+1)=Z(W)+1 .
 \label{eq:map}
\end{equation}
Here $p$ is the dimensionless velocity potential, whereas $q$ measures physical distance along the horizontal. At a fixed time the origins can be chosen so that $q=X(p)$ on the boundary. The derivative $D=\mdif Z/\mdif W$ is analytic and periodic, with $D\to1$ at infinity. On the wall $D=X_p+\miunit Y_p=J\mathrm{e}^{\miunit\theta}$, $J=|D|=U_0/U_e$. The analytic function $\log D=-\Lambda+\miunit\theta$ (branch tending to zero at infinity) implies
\begin{equation}
 \Lambda=\Hilb_p\theta,\qquad \mavg{\theta}_p=0,\qquad
 X_p=\mathrm{e}^{-\Hilb_p\theta}\cos\theta,\quad
 Y_p=\mathrm{e}^{-\Hilb_p\theta}\sin\theta.
 \label{eq:exactHilbert}
\end{equation}
The mean of $D$ is unity, so integration yields the required horizontal period and zero net vertical displacement. A boundary solution must additionally give an admissible map (in particular $X_p>0$ for a graph). For a prescribed potential-coordinate age, the exact local power-law equation is obtained from \eqref{eq:RHlocal} with $\Hilb_q$ replaced by $\Hilb_p$, $\psi_v=0$ and $\ell=\ell(p)$; it is not obtained by merely retaining the trigonometric terms in physical space. If $\ell$ instead denotes actual arclength, it depends on $D$ and makes this a different, nonlocal closure.

There is a useful uniqueness result for the potential-coordinate equation with fixed $\ell(p)$. Suppose two admissible solutions have tangent angles in the monotone branch
\begin{equation}
 -\arctan\mu<\theta<\arctan(1/\mu).
 \label{eq:branch}
\end{equation}
On this interval the function $g(\theta)=\log(\mu\cos\theta+\sin\theta)$ is strictly increasing. Subtracting the two equations and taking the inner product with the angle difference, $\Hilb_p$ makes no contribution by skew-adjointness, and the constants make no contribution because each angle has zero mean. The integral of $(\theta_1-\theta_2)(g(\theta_1)-g(\theta_2))$ must vanish, which is possible only for $\theta_1=\theta_2$. This proves at most one solution on the specified branch, not global existence or uniqueness when slopes leave it. For constant age the flat solution belongs to the branch and is the only one there. The restriction is important: the normal recession is not a globally monotone function of angle.

\subsection{Potential-age transport: an exactly solvable case}
To identify a transfer law admitting an explicit finite-slope solution, consider a high-P\'eclet-number limit in which the thermal layer is much thicker than the viscous layer and the velocity within it is approximated by potential flow. For the steady advection--diffusion equation in conformal coordinates,
\begin{equation}
 \partial_\Phi T=\alpha_w(\partial_{\Phi}^2T+\partial_{\Psi}^2T),
 \label{eq:advection}
\end{equation}
where $\alpha_w$ is the water thermal diffusivity. This follows because the factor $|\nabla\Phi|^2$ cancels from the advection and diffusion terms. Neglecting diffusion along $\Phi$, the half-plane diffusion solution after a thermal reset at $\Phi_r$ has $T=T_f+(T_\infty-T_f)\operatorname{erf}(\Psi/[2\sqrt{\alpha_w(\Phi-\Phi_r)}])$. The water-side wall flux is therefore
\begin{equation}
 Q_w=\frac{\kappa_w(T_\infty-T_f)U_e}{\sqrt{\upi\alpha_w(\Phi-\Phi_r)}}.
 \label{eq:potentialage}
\end{equation}
Here $\kappa_w$ is the water thermal conductivity, $T_\infty$ is the outer water temperature and $T_f$ is the melting temperature. The heat flux depends on the potential age $\Phi-\Phi_r=\int U_e\mdif l$ (where $l$ is arclength); the local power of $U_e$ is one, not one-half. The uniform-speed form is recovered when $\Phi-\Phi_r=U_e(l-l_r)$. For a periodic renewal process we introduce a smooth positive dimensionless potential-age factor $f(p)$, with $f\propto(p-p_r)^{-1/2}$ on a single idealised one-sided branch. A repeated reset is an additional physical assumption, not a consequence of the attached potential flow. The case considered next is the class of laws
\begin{equation}
 m_n=B\frac{U_e}{U_0}f(p)=\frac{Bf(p)}{J},\qquad
 B=\frac{\kappa_w(T_\infty-T_f)}{\rho_i L_f}\sqrt{\frac{U_0}{\upi\alpha_w\lambda}}
 \label{eq:ageexact}
\end{equation}
for the particular normalisation in \eqref{eq:potentialage}; a constant factor in $f$ may instead be absorbed in $B$. The exact solvability of this class does not require that the prescribed $f$ be obtained from a diffusion reset. This thermal-layer approximation is not appropriate for the cold freshwater in the flume (Prandtl number $\Pran\approx13$); it is used as an exactly solvable reference, not as the experimental heat-transfer closure.

Multiplying the exact kinematic equation \eqref{eq:kin} by $J$ cancels the speed factor in \eqref{eq:ageexact}:
\begin{equation}
 V X_p+cY_p=B f(p).
 \label{eq:oblique}
\end{equation}
This is a \emph{linear} oblique boundary condition for the complex derivative, without a slope expansion. Analyticity of $D$ gives $Y_p=\Hilb_p(X_p-1)$. Averaging \eqref{eq:oblique} yields $V=B\mavg{f}_p$ and $c=B\mavg{f}_p/\mu$, where $\mavg{\cdot}_p$ is over one potential period. Let $g=f/\mavg{f}_p-1$. Equation \eqref{eq:oblique} becomes $(\mu I+\Hilb_p)(X_p-1)=\mu g$. Its unique solution in the normalised periodic analytic class is
\begin{equation}
 \boxed{\begin{aligned}
 X_p&=1+\frac{\mu}{1+\mu^2}(\mu g-\Hilb_p g),\\
 Y_p&=\frac{\mu}{1+\mu^2}(g+\mu\Hilb_p g).
 \end{aligned}}\label{eq:exactSolution}
\end{equation}
Integrating gives $X(p)$ and $Y(p)$, up to a translation, directly from the prescribed $f$ and $\mu$. The identity $\mavg{Y_p}_p=0$ enforces periodicity, and $V=B\mavg{f}_p$ is consistent with the mean vertical melt in physical space: $\int_0^1m_n J\mdif p=V$. No iteration for the boundary shape is required. A general local power law would instead produce a factor $J^{1-a}$ on the right-hand side of \eqref{eq:oblique}; the cancellation for the speed-linear potential-age law is the special structure giving exact linearity.

\subsection{Admissibility and examples}
For a continuously differentiable positive $f$ with sufficient regularity for the Hilbert transform, a sufficient condition for a regular single-valued solution is
\begin{equation}
 \min_p\left[1+\frac{\mu}{1+\mu^2}(\mu g-\Hilb_p g)\right]>0.
 \label{eq:admissible}
\end{equation}
Indeed $\operatorname{Re} D>0$ on the wall and $\operatorname{Re} D\to1$ at infinity. The maximum principle gives $\operatorname{Re} D>0$ in the upper half-plane; integration of $D$ along the segment joining any two points in that convex domain then proves univalence. Equation \eqref{eq:admissible} ensures a regular graph with no stagnation for bounded $D$, while positive $f$ gives positive normal melt by \eqref{eq:ageexact}. If $X_p$ is negative somewhere, the boundary is not a single-valued graph in the direction of translation. A singular forcing must therefore be treated as a limit and tested for admissibility rather than interpreted as a physical divergent flux. 

For $f/\mavg f=1+\delta\cos(2\upi p)$ with $|\delta|<1$, the oscillatory part of the derivative has magnitude $R=\mu|\delta|/(1+\mu^2)^{1/2}<1$. A translation of the potential origin puts the crest at $p=0$, giving the exact parametric shape
\begin{equation}
 X=p-\frac{R}{2\upi}\sin(2\upi p),\qquad
 Y=\frac{R}{2\upi}\cos(2\upi p),\qquad
 \frac{\Delta}{\lambda}=\frac{R}{\upi} .
 \label{eq:trochoid}
\end{equation}
This profile is symmetric in physical space; finite slope alone does not generate the observed asymmetry. The small-forcing limit of \eqref{eq:exactSolution} is exactly \eqref{eq:resolvent} for $a=1$ and $F=-\log(f/\mavg f)$ to first order. This provides an independent consistency check on the sign of the Hilbert relation and the role of the potential coordinate.

\begin{figure}[!htbp]
\centering\includegraphics[width=\linewidth]{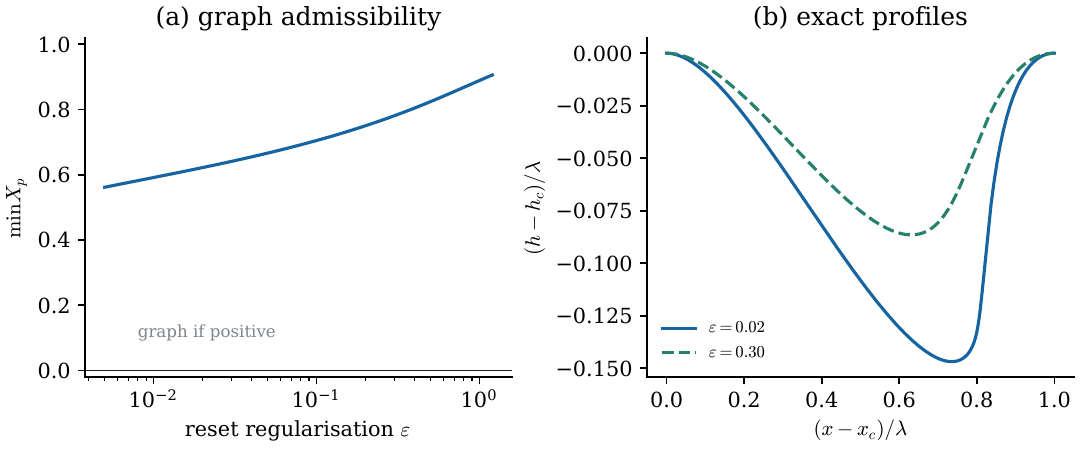}
\caption{Exact finite-slope solutions of \eqref{eq:exactSolution} with $f=[4\sin^2(\upi p)+\varepsilon^2]^{-1/4}$ and $\varphi=40^\circ$. (a) The minimum of $X_p$ is positive over the resolved range $0.005\leq\varepsilon\leq1.2$; the curve quantifies the margin to loss of a regular graph. It is not a guarantee in the singular limit. (b) Profiles at two reset regularisations, in the reconstructed physical coordinate and aligned at the crest. Both are attached-flow solutions with a steep rising face. Figure prepared with AI-assisted scripting.}
\label{fig:exact}
\end{figure}

To compare with the analytical logarithmic-reset family, take $f=[4\sin^2(\upi p)+\varepsilon^2]^{-1/4}$. The symmetric age distribution is a prescribed smooth surrogate. Its exact reconstruction is shown in figure~\ref{fig:exact}. At $\varphi=40^\circ$, the relief is 0.147 for $\varepsilon=0.02$ and 0.087 for $\varepsilon=0.3$, with $\min X_p=0.622$ and 0.781, respectively. The finite-slope solution remains asymmetric in the wrong sense for ice scallops: the narrow region of large positive slope lies on the rising face. Thus the incorrect fore--aft asymmetry of the attached solutions persists even when the finite-slope geometry is treated exactly.

\subsection{Inverse forcing and a restriction on passive nonlocal response}\label{sec:inverse_exact}
The oblique condition can be used independently of the potential-age approximation. For a given regular conformal map, introduce the dimensionless net flux per unit potential coordinate,
\begin{equation}
 f_{\mathrm{req}}(p)=\frac{J(p)[Q_w(p)-Q_i(p)]}{\rho_i L_f V}
                 = X_p+\frac{Y_p}{\mu} .
 \label{eq:required}
\end{equation}
The last equality is exact under the travelling-graph ansatz. In particular $\mavg{f_{\mathrm{req}}}_p=1$. Relative to the speed-linear, constant-age reference, which has $f=1$, the required correction is $g_{\mathrm{req}}=f_{\mathrm{req}}-1$. The correction includes the effects of unknown ice conduction and all departures from the reference scalar law; it cannot be identified with turbulent heat flux alone. This use of the RH problem does not require that the actual turbulent flow be potential. The harmonic map of the actual geometry supplies a reference coordinate and a geometric factor; within a separated region its computed tangential velocity is not the measured velocity.

For prescribed smooth $g$ the solution \eqref{eq:exactSolution} gives, by skew-adjointness and isometry of $\Hilb_p$ on zero-mean functions,
\begin{equation}
 \|X_p-1\|_2^2=\|Y_p\|_2^2=\frac{\mu^2}{1+\mu^2}\|g\|_2^2 .
 \label{eq:normexact}
\end{equation}
Here and below norms are over a unit period. Thus a large variation of the metric or tangent cannot be sustained by an arbitrarily weak prescribed projected flux. Consider a non-negative periodic convolution kernel $\mathcal K$ of unit integral in $p$ and a prescribed forcing $g_0$, with $g=\mathcal K*g_0$. Since the RH resolvent and the zero-mean integration operator commute with convolution, the two components of the perturbed map are convolved by the same kernel:
\begin{equation}
 X-p=\mathcal K*(X_0-p),\qquad Y-\mavg{Y}_p=\mathcal K*(Y_0-\mavg{Y_0}_p).
 \label{eq:commute}
\end{equation}
The subscript zero here denotes the solution with forcing $g_0$ and the same $\mu$ and period, with horizontal and vertical origins fixed. Positivity and normalisation imply $\min Y_0\leq Y(p)\leq\max Y_0$ (with the same mean height). Consequently, for admissible maps,
\begin{equation}
 (\Delta/\lambda)_{\mathcal K}\leq(\Delta/\lambda)_0,\qquad
 \|Y_p\|_{2,\mathcal K}\leq\|Y_p\|_{2,0} .
 \label{eq:contraction}
\end{equation}
The first result applies to physical relief because changing from $p$ to the monotone physical coordinate does not alter the range of height. Also $X_p=\mathcal K*X_{0,p}$, so a positive graph margin cannot be lost under such filtering of a prescribed admissible forcing. A pure delay in $p$, $\mathcal K(p)=\delta_{\mathrm{per}}(p-d_p)$, preserves both relief and shape: after translating the horizontal origin by $d_p$, the solution is exactly the original one. It cannot independently move the melting pattern relative to the geometry. These are exact results for the speed-linear projected-forcing problem with a \emph{prescribed} source; they are not a monotonicity theorem for a source that changes with the interface, nor for a convolution in physical $x$ acting on normal heat flux. This distinction is central when testing separated-flow closures.

\section{Crest separation as a change in thermal forcing}\label{sec:separation}
\subsection{A two-branch model}

The attached solutions fail to represent the sheltered lee face observed by \citet{Gilpin1980} and \citet{Bushuk2019}. Following \citet{BlumbergCurl1974}, we prescribe separation at the crest ($q=0$) and reattachment at $q=L_s/\lambda\equiv l_s$. The outer flow sees a dividing streamline over the bubble, where the reverse-flow speed is approximated by $rU_0$. Thermal renewal is assumed at reattachment, with thermal age increasing in opposite directions along the reverse-flow and attached branches. This is a reduced representation of sheltering, not a solution for the separated velocity or scalar fields; in particular, it neglects the fluctuating wall stresses associated with enhanced near-reattachment transfer \citep{VogelEaton1985}.

We return to the physical coordinate $q$ and approximate normal melting by vertical melting. Retaining the exponential of the logarithmic transfer law, rather than linearising it, ensures positive melting:

\begin{equation}
 1+\frac{s}{\mu}=\exp\!\left(a\Lambda(q)-b\log\ell_\varepsilon(q)+C_s\right),\qquad
 \Lambda(q)=\begin{cases}
 \log r,&0<q<l_s,\\
 \Hilb_q s_o,&l_s<q<1,
 \end{cases}
 \label{eq:sep}
\end{equation}
where $\ell_\varepsilon=[(2\upi(q-l_s))^2+\varepsilon^2]^{1/2}$, and $s_o$ denotes the slope of the boundary seen by the potential flow. The cut-off uses the angular convention in \eqref{eq:eps}. Equation \eqref{eq:sep} closes $M$, rather than $m_n$; at finite slope the distinction is non-negligible. Periodicity enforces $\mavg{s}_q=0$ or, equivalently,
\begin{equation}
 C_s=-\log\mavg{\exp(a\Lambda-b\log\ell_\varepsilon)}_q .
 \label{eq:normalisation}
\end{equation}

The outer boundary is modelled as a parabola on the separation interval, leaving the crest tangent to the incoming wall and joining the wall at reattachment. With $s_c=s(0^-)$ and $D_s=\int_0^{l_s}s\mdif q$,
\begin{equation}
 s_o(q)=\begin{cases}
 s_c(1-2q/l_s)+2qD_s/l_s^2,&0<q<l_s,\\
 s(q),&l_s<q<1 .
 \end{cases}
 \label{eq:dividing}
\end{equation}
The parabola is a prescribed approximation to the free streamline and may have a slope discontinuity at reattachment. The parameter $l_s$ is determined by requiring the maximum gap between the parabola and the wall, $d_b$, to satisfy $l_s/d_b=5$. This is a phenomenological identification of the model bubble aspect ratio with the approximately $5:1$ mean recirculation-eddy aspect ratio reported by \citet{Bushuk2019}. Their reported characteristic trough speed of $0.20\,\mathrm{m\,s^{-1}}$ relative to $0.90\,\mathrm{m\,s^{-1}}$ in the outer flow motivates $r=0.2$; the measured typical trough speed is not a direct measurement of a spatially uniform reverse velocity. Neither quantity fixes the actual separation bubble uniquely. We accept local solutions only when, within discretisation tolerance, the separation point coincides with the computed crest and the dividing streamline lies above the ice.

\subsection{Numerical solutions and heat-law sensitivity}
The periodic problem is solved by Newton iteration on 1024 midpoint nodes for $s$ and $C_s$, with a scalar bracketing search for $l_s$ over $0.3\leq l_s\leq0.9$ (appendix~\ref{app:checks}). Failure to locate an admissible bracket on this interval is not a proof of non-existence. For comparison, the attached exponential law uses the symmetric age \eqref{eq:eps} without a bubble. The two regularisations, $\varepsilon=0.05$ and 0.30, correspond to renewal lengths of approximately $0.008\lambda$ and $0.048\lambda$.

\begin{table}
\centering\small

\setlength\tabcolsep{4pt}
\begin{tabular}{llccccccc}
\toprule
Law & $\varepsilon$ & Bubble & $l_s$ & $\Delta/\lambda$ & $q_t$ & Lee/rising & $q_{\min}$ & $q_{\max}$\\
\midrule
Laminar & 0.05 & No & -- & 0.140 & 0.70 & $11/25^\circ$ & 0.39 & 0.78\\
& & Yes & 0.60 & 0.221 & 0.53 & $22/25^\circ$ & 0.00 & 0.60\\
& 0.30 & No & -- & 0.099 & 0.64 & $9/15^\circ$ & 0.35 & 0.78\\
& & Yes & 0.59 & 0.189 & 0.52 & $20/21^\circ$ & 0.00 & 0.65\\
\addlinespace
$\Rey^{2/3}$ & 0.05 & No & -- & 0.084 & 0.67 & $7/14^\circ$ & 0.39 & 0.75\\
& & Yes & 0.44 & 0.169 & 0.42 & $22/16^\circ$ & 0.00 & 0.47\\
& 0.30 & No & -- & 0.061 & 0.62 & $6/9^\circ$ & 0.36 & 0.75\\
& & Yes & 0.42 & 0.159 & 0.43 & $20/16^\circ$ & 0.00 & 0.53\\
\addlinespace
Turbulent BL & 0.05 & No & -- & 0.047 & 0.65 & $4/8^\circ$ & 0.40 & 0.72\\
& 0.30 & No & -- & 0.035 & 0.61 & $3/5^\circ$ & 0.36 & 0.73\\
\bottomrule
\end{tabular}
\caption{Reduced separation model at $\varphi=40^\circ$, $r=0.2$ and prescribed bubble aspect ratio 5. All quantities except the angles are dimensionless; positions are measured downstream of the crest. The face angles are mean inclinations $\arctan[(\Delta/\lambda)/q_t]$ (lee) and $\arctan[(\Delta/\lambda)/(1-q_t)]$ (rising). For the separated turbulent exponent pair, the aspect-ratio search found no admissible bracket on the stated interval.}
\label{tab:sep}
\end{table}

Introducing separation increases relief and moves the trough upstream (table~\ref{tab:sep}). Immediately behind the crest, the switch to the sheltered branch decreases the melt rate and produces a steep descending face; the post-crest inclination is approximately $26^\circ$--$29^\circ$ for the accepted roots. The sharp corners reflect the discontinuous closure, rather than a physical singularity. For the $\Rey^{2/3}$ law, the mean lee inclination exceeds the rising inclination, whereas the laminar pair retains a slightly steeper rising face. Thus separation does not, by itself, guarantee the observed asymmetry. The redistribution of melting between the two branches must be sufficiently strong to satisfy the face-integrated constraints of \S\,\ref{sec:faceconstraint} with a trough in the first half of the period. The experimental comparison below tests this mechanism quantitatively.

\section{Comparison with the experiments}\label{sec:comparison}

\subsection{Geometry of the equilibrium regime}
For experiment 1a we extract the seven vector traces in figure 3(c) of \citet{Bushuk2019}, which are successive profiles in the translating and receding frame. The reference wavelength, $89.1\,\mathrm{mm}$, is obtained from the two discernible crests in the 227.1 min trace and applied to all seven profiles, since the second crest is not consistently resolved. Profiles are aligned at the first interior crest without amplitude scaling. The first-crest reliefs range from 0.144 to 0.151 and the trough positions from 0.388 to 0.438, normalised by the reference wavelength. The difference in adjacent crest elevations (approximately 1 mm) and the three-dimensionality of the measured scallops preclude exact periodicity of individual traces. The reported interface-identification uncertainty is also about 1 mm; the ranges are descriptive, not confidence intervals from independent experiments.

\begin{figure}[!htbp]
\centering\includegraphics[width=\linewidth]{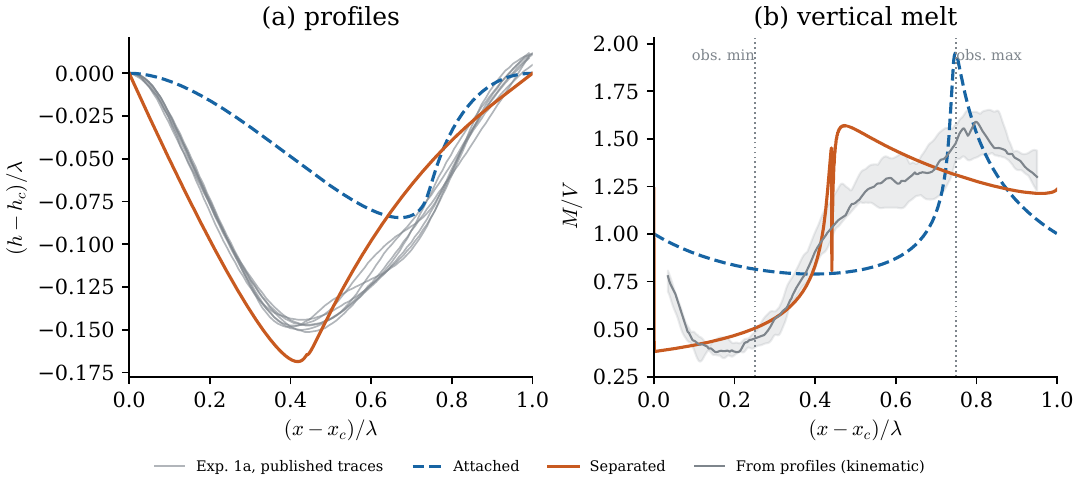}
\caption{Comparison with the equilibrium regime of \citet{Bushuk2019}, experiment 1a. (a) Published profiles digitised from their figure 3(c), aligned at their first crest and normalised by the approximately 89 mm spacing from the 227.1 min trace (grey), compared with the attached and separated exponential closures with $(a,b)=(2/3,1/3)$, $\varepsilon=0.05$ and $\varphi=40^\circ$. (b) Model vertical melt rate. The thin grey curve is the median of $1+s/\mu$ inferred kinematically from the digitised profiles, with the envelope across seven traces; it is not an independent measurement of heat flux. Vertical dotted lines give the approximate experimental melt-rate extrema reported for figure 3(d). Figure prepared with AI-assisted scripting.}
\label{fig:comparison}
\end{figure}

Figure~\ref{fig:comparison}(a) compares the attached and separated $\Rey^{2/3}$ models at the measured $\varphi=40^\circ$. With $\varepsilon=0.05$, the attached model underpredicts relief (0.084) and places the trough too far downstream ($q_t=0.672$). The separated model predicts relief 0.169 and $q_t=0.418$, capturing the observed asymmetry while overpredicting first-crest relief by about 12--17\%. The predictions use the specified transfer law and flow-based bubble parameters, not a heat-flux law inferred from the observed shape or an optimised amplitude.

To quantify agreement over the resolved profile, we interpolate the crest-aligned traces onto 300 equally spaced points on $0.035\leq q\leq0.95$ and compute the root-mean-square (RMS) difference $e_H$ from their pointwise median (table~\ref{tab:profileerror}). No additional phase, elevation or amplitude adjustment is made. Separation reduces $e_H$ from 0.0574 to 0.0199 for $\varepsilon=0.05$, and from 0.0658 to 0.0143 for $\varepsilon=0.30$: reductions of 65\% and 78\%, respectively. The latter error corresponds to about 1.3 mm, comparable in magnitude to the reported interface-identification uncertainty. Nevertheless, systematic differences in crest curvature and the rising face remain. This conditional comparison supports the sheltering mechanism but does not establish a universal exponent or validate wavelength selection.

The face balances \eqref{eq:facemeans} explain the improvement. For representative experimental values $d_h=0.15$, $q_t=0.40$ and $\mu=\tan40^\circ$, the mean vertical melting rates on the lee and rising faces are $0.55V$ and $1.30V$, respectively. At $\varepsilon=0.05$ the attached model gives $0.85V$ and $1.31V$, whereas the separated model gives $0.52V$ and $1.35V$. Thus the improvement arises principally from suppressing melting on the sheltered face, not from a large change in mean melting on the rising face. Equation \eqref{eq:facebound} further requires a minimum RMS variation of approximately 0.365 in $M/V$. These values are inferred from geometry and the imposed kinematic ratio, not independently measured fluxes.

\begin{table}
\centering\small

\setlength\tabcolsep{5pt}
\begin{tabular}{llcccc}
\toprule
$\varepsilon$ & Closure & $\Delta/\lambda$ & $q_t$ & $e_H$ & $e_M$ \\
\midrule
0.05 & Attached & 0.084 & 0.672 & 0.0574 (0.0560--0.0583) & 0.317 (0.306--0.345) \\
 & Separated & 0.169 & 0.418 & 0.0199 (0.0174--0.0218) & 0.190 (0.171--0.216) \\
0.30 & Attached & 0.061 & 0.624 & 0.0658 (0.0638--0.0670) & 0.303 (0.295--0.331) \\
 & Separated & 0.159 & 0.430 & 0.0143 (0.0120--0.0164) & 0.148 (0.121--0.190) \\
\bottomrule
\end{tabular}
\caption{Whole-profile comparison for the $\Rey^{2/3}$ closures in experiment 1a, over the same crest-aligned interval. $e_H$ is the RMS difference in dimensionless height from the pointwise median published profile; $e_M$ is the corresponding difference in normalised vertical melt inferred from the geometry as described in \S\,\ref{sec:meltphase}. Parentheses give the range of RMS errors against individual traces. The two regularisations are the pre-existing choices of table~\ref{tab:sep}, not optimised fits.}
\label{tab:profileerror}
\end{table}

\subsection{Melt-rate phase: the more discriminating test}\label{sec:meltphase}
The local melting distribution provides a more discriminating test than elevation. From \eqref{eq:kin}, the vertical melt rate required by a travelling profile is $M/V=1+H_q/\mu$.

For each trace we estimate the derivative using a local cubic Savitzky--Golay filter of 31 nodes on a uniform grid of spacing $0.002\lambda$ (span approximately $0.06\lambda$). Over the common interior interval $0.035\leq q\leq0.95$, the median kinematic melt profile has its minimum near 0.21 and maximum near 0.80, broadly consistent with the observed extrema near 0.25 and 0.75 reported in \citet{Bushuk2019}, figure 3(d). The derivative is sensitive to smoothing and imperfect alignment. The reported melt profile was also averaged in laboratory coordinates, so the comparison of extrema is approximate.

The attached model gives a melt maximum at approximately 0.75 but the minimum is late, near 0.39; its phase profile accompanies the wrong geometry. The separated model gives a minimum immediately behind the crest and a maximum near $0.47\lambda$, rather than the experimental maximum near $0.75\lambda$. Although separation decreases the melt-profile RMS error (table~\ref{tab:profileerror}), the minimum remains too close to the crest and the maximum too strongly tied to reattachment. The disparity between geometric and local melting agreement has an exact spectral basis. For two periodic travelling profiles at the same $\mu$ and in the same horizontal phase convention, let $\delta H$ and $\delta\mathcal M$ denote the differences in height and normalised vertical melting. After subtracting the mean height difference, Parseval's identity and \eqref{eq:phase} give
\begin{equation}
 \|\delta H-\mavg{\delta H}_q\|_2^2
 =\frac{\mu^2}{4\upi^2}\sum_{n\ne0}
 \frac{|\delta\mathcal M_n|^2}{n^2}.
 \label{eq:shapeerror}
\end{equation}
Elevation is a spatial integral of melting: the squared contribution of the $n$th melt-rate error is weighted by $1/n^2$. A model may therefore reproduce the shape while misrepresenting local extrema. Equation \eqref{eq:shapeerror} applies over a full period, not directly to the finite-window errors in table~\ref{tab:profileerror}.

In experiment 4, the maxima of integrated shear production, turbulent kinetic energy (TKE) and melting occur successively downstream (\citealp{Bushuk2019}, figure 11). This ordering is consistent with transport and redistribution of heat within the separated region rather than an instantaneous thermal reset. The observations motivate the nonlocal test in \S\,\ref{sec:relax}, but do not uniquely identify a thermal closure.

\subsection{Geometry-conditioned inverse RH target}\label{sec:inverse_data}
To estimate the forcing required by the observed geometry independently of the forward closure, we fit each digitised trace on $0\leq q\leq1$ with a periodic Fourier series of degree $m=2$--6. The periodic fit avoids a discontinuity associated with unequal adjacent crest heights. For the reconstructed graph $H_m$, the conformal map is obtained from the nonlinear boundary correspondence
\begin{equation}
 X(p)=p-\Hilb_p[H_m(X(p))],\qquad Y(p)=H_m(X(p)).
 \label{eq:invmap}
\end{equation}
We solve for $X-p$ on 2048 uniform nodes by a Krylov method and differentiate spectrally to evaluate \eqref{eq:required} (appendix~\ref{app:checks}). Only regular graphs with positive net melting are retained.

\begin{figure}[!htbp]
\centering\includegraphics[width=\linewidth]{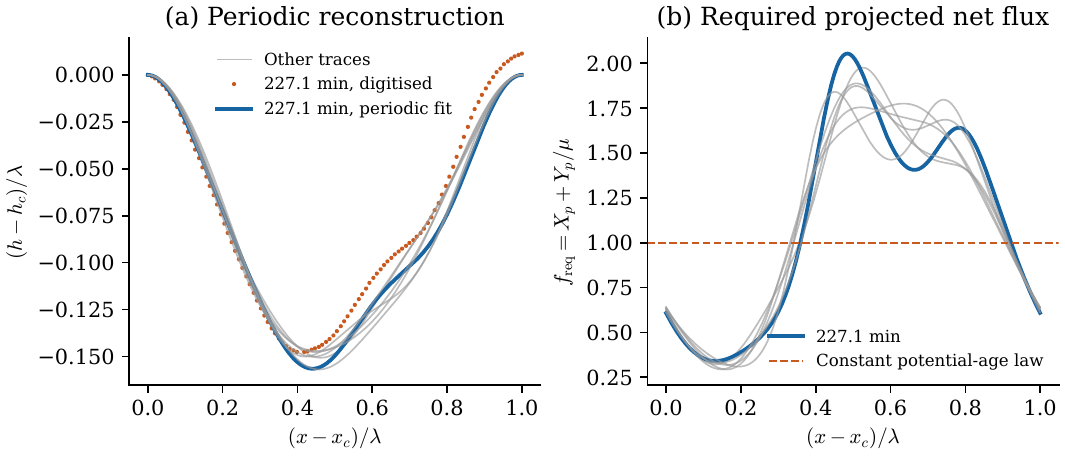}
\caption{Inverse RH diagnostic for experiment 1a. (a) Degree-three periodic reconstructions of the seven published elevation traces; one trace is highlighted together with its digitised points. Profiles are aligned at their reconstructed crest. (b) Required projected net heat flux $f_{\mathrm{req}}=X_p+Y_p/\mu$, displayed in the physical coordinate. It is inferred from geometry and the reported $\mu$; it is neither measured water-side heat flux nor a validation of a turbulence law. The constant potential-age reference has $f=1$. Figure prepared with AI-assisted scripting.}
\label{fig:inverse}
\end{figure}

\begin{table}
\centering\small

\begin{tabular}{ccccc}
\toprule
$m$ & $\Delta/\lambda$ & $\min X_p$ & $\|g\|_2$ & fit RMS$/\lambda$ \\
\midrule
2 & 0.144--0.151 & 0.621--0.659 & 0.509--0.538 & 0.0012--0.0040 \\
3 & 0.147--0.157 & 0.607--0.640 & 0.514--0.542 & 0.0010--0.0018 \\
4 & 0.149--0.157 & 0.603--0.636 & 0.514--0.544 & 0.0009--0.0013 \\
5 & 0.148--0.157 & 0.597--0.623 & 0.514--0.544 & 0.0006--0.0012 \\
6 & 0.149--0.157 & 0.589--0.617 & 0.515--0.545 & 0.0005--0.0012 \\
\bottomrule
\end{tabular}
\caption{Sensitivity of the inverse diagnostic to the number $m$ of Fourier modes retained in the periodic fit. Entries are ranges over the seven traces of experiment 1a, which are not seven independent runs. The flux is normalised in potential space as in \eqref{eq:required}; $g=f_{\mathrm{req}}-1$.}
\label{tab:inverse}
\end{table}

The degree-three reconstructions (figure~\ref{fig:inverse}) give $\|g_{\mathrm{req}}\|_2=0.514$--0.542, with $\min X_p=0.607$--0.640. Varying the number of retained harmonics from two to six changes the RMS projected flux fluctuation only modestly (table~\ref{tab:inverse}). Thus the observed geometry requires non-uniform projected net forcing of approximately half the mean, even after the potential-flow metric is factored out. A uniform change in the heat-transfer coefficient cannot supply this variation. In contrast to the bound in \eqref{eq:facebound}, which concerns vertical melting in physical space, this measure concerns net forcing per unit potential coordinate. Neither is an independent measurement of water-side heat flux.

The small-slope inverse gives a complementary interpretation. Denote the residual from a constant-age attached reference by $\mathcal R=\mathcal M-1-a\Hilb_qs$. Using \eqref{eq:kin} and orthogonality of $s$ and $\Hilb_qs$ gives
\begin{equation}
 \mathcal R=\mu^{-1}s-a\Hilb_qs,\qquad
 \|\mathcal R\|_2^2=(\mu^{-2}+a^2)\|s\|_2^2,\qquad
 \mavg{s\mathcal R}_q=\mu^{-1}\|s\|_2^2.
 \label{eq:resnorm}
\end{equation}
For $a=2/3$ the degree-three fits give $\|\mathcal R\|_2=0.447$--0.475, although fitted slopes of order 0.5 favour the finite-slope diagnostic. For $n>0$ and nonzero topography, $\mathcal R_n/(\Hilb_qs)_n=-a+\miunit/\mu$. A positive-gain, first-order downstream relaxation of the potential acceleration has positive real and negative imaginary parts, and cannot supply this correction to the constant-age reference. This argument complements \eqref{eq:residual}; it is not a restriction on arbitrary turbulent transport kernels.

\section{Limits of a passive redistribution of melting}\label{sec:relax}
The separated calculation demonstrates that a reduced description of sheltering can account for much of the geometry. Does the remaining phase discrepancy require a new source of thermal forcing, or is it sufficient to redistribute the local source downstream? Let $\mathcal M_0[s]$ denote the right-hand side of \eqref{eq:sep} normalised to unit physical-space mean. A minimal relaxation law for $\mathcal M=M/V$ is
\begin{equation}
 (I+\ell_T\partial_q)\mathcal M=\mathcal M_0[s],\qquad s=\mu(\mathcal M-1),\qquad \ell_T=L_T/\lambda .
 \label{eq:relax}
\end{equation}
It is a periodic convolution with a positive exponential kernel, with Fourier multiplier
\begin{equation}
 T_n=\frac{1}{1+2\upi\miunit n\ell_T},\qquad
 |T_n|=\frac{1}{\sqrt{1+(2\upi n\ell_T)^2}},\qquad
 \arg T_n=-\arctan(2\upi n\ell_T).
 \label{eq:filter}
\end{equation}
The phase and attenuation are coupled ($|T_n|=\cos\arg T_n$); the higher harmonics responsible for asymmetry are particularly attenuated. This is not the exact contraction in \eqref{eq:contraction}, which applies to a prescribed forcing in potential space. Here $\mathcal M_0$ depends on the geometry and the convolution acts in physical space. We therefore solve \eqref{eq:relax} self-consistently, retaining $(a,b)=(2/3,1/3)$, $\varepsilon=0.05$, $r=0.2$ and $\mu=\tan40^\circ$. We test both fixed separation length $l_s=0.4409$ and the numerically located branch satisfying the bubble aspect ratio of five. We check whether the computed crest remains at the imposed separation point (appendix~\ref{app:checks}).

\begin{figure}[!htbp]
\centering\includegraphics[width=\linewidth]{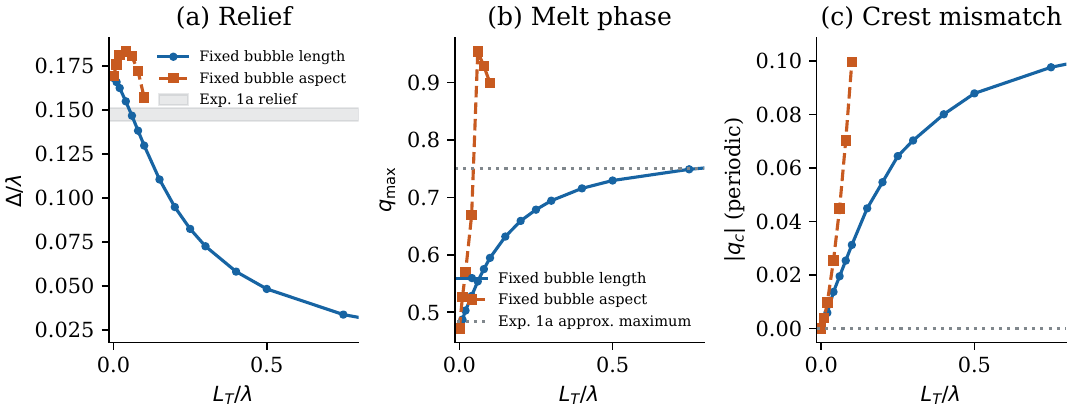}
\caption{Coupled continuation with downstream exponential relaxation. Solid curves fix $l_s=0.4409$; dashed curves follow the numerically located aspect-five branch. (a) Relief; grey band is the digitised experiment 1a range using the first crest. (b) Melt-rate maximum measured from the computed crest, with the approximate experimental target. (c) Periodic displacement of the crest from the imposed separation point. Nonzero displacements persisting with resolution are inconsistent with the crest-separation assumption. The dashed continuation is not a validated second equilibrium family. Figure prepared with AI-assisted scripting.}
\label{fig:relax}
\end{figure}

The trade-off on the sampled branches is shown in figure~\ref{fig:relax}. At fixed separation length, $\ell_T=0.04$ gives relief 0.155 and a melt maximum at $q=0.528$; increasing $\ell_T$ to 0.75 brings the maximum to $q=0.749$ but reduces relief to 0.034. The computed crest also moves away from the imposed separation point. Adjusting the separation length to satisfy the original aspect-ratio constraint does not remove this mismatch. A pure spatial delay of the same source preserves the relief much better, but moves the crest approximately with the delay; at $d/\lambda=0.10$ the dividing streamline intersects the ice. Neither tested modification simultaneously reproduces phase and relief while retaining consistent crest separation. Together with \eqref{eq:contraction}, these results suggest that the spatial distribution of the thermal source itself must be reconsidered.

\section{Discussion}\label{sec:discussion}
\subsection{Equilibrium morphology as a constraint on melting}
The theory separates three elements of the travelling-interface problem. The Stefan kinematics prescribe the net melting required by a given shape and kinematic ratio. The RH relation describes the nonlocal geometric response of an outer potential flow. A thermal closure is then needed to determine which of the admissible shapes is sustained. Neither $\lambda$ nor $\mu$ is selected by the present model. This distinction is important: the results are conditional equilibrium solutions, rather than a theory of scallop initiation or amplitude saturation.

The explicit finite-slope solution isolates a solvable class of closures in which the potential-flow speed cancels the conformal metric in the Stefan condition. Although the potential-age law is not a realistic turbulent heat-transfer law for the experiments, the same conformal representation can be used inversely without assuming irrotationality of the actual flow. Its value lies in providing a quantitative target for thermal models. In particular, the measured geometry cannot be sustained by the constant-age attached reference, and its required projected net forcing varies by approximately half its mean. The integral face balances give this constraint a direct physical interpretation: a mature lee-steepened scallop requires sufficiently suppressed mean melting on the lee face to balance enhanced melting on the longer rising face.

\subsection{What does the separation model explain?}
The main benefit of crest sheltering is that it changes the relative melting rates on the two faces. It thereby accounts for the reversal of asymmetry that neither the small-slope nor the exact finite-slope attached examples reproduce. However, the geometric improvement does not validate the assumed thermal reset or uniform reverse speed. The local melting distribution still has the wrong extrema, despite the improvement in elevation. The distinction follows from \eqref{eq:shapeerror}: elevation constrains an integrated response, whereas the local heat-transfer law must also satisfy the slope-dependent phase relation.

The inverse result and the nonlocal tests clarify what an improved thermal model must accomplish. At fixed prescribed potential-coordinate forcing, positive convolution can only smooth the solution; a pure delay cannot shift the melting distribution independently of the interface. The coupled numerical tests in physical space are not covered by that theorem, but display a related phase--amplitude trade-off and loss of crest-separation consistency. Thus, the simple delayed or relaxed versions of the adopted source are insufficient. The downstream sequence of shear production, TKE and melting in experiment 4 suggests a distributed thermal source associated with transport in the separated region. Determining that source requires further physical information, in particular water-side heat flux and ice-side conduction measured separately. The data here do not identify a unique turbulent closure.

\subsection{Implications for morphological and thermal scaling}\label{sec:scaling}
The equilibrium shape and the dimensional rates of interface motion have distinct controls. From \eqref{eq:kin} and the local normal-melting law \eqref{eq:law}, averaging over a wavelength yields
\begin{equation}
 V=K U_0^a\lambda^{-b}\mathcal A,\qquad
 c=V/\mu,\qquad
 \mathcal A=\int_0^1\left(\frac{U_e}{U_0}\right)^a
 \frac{\ell^{-b}}{\cos\theta}\,\mdif q.
 \label{eq:dimensional_scaling}
\end{equation}
Here $\mathcal A$ is dimensionless and depends on the shape and the spatial transfer law. At fixed $\lambda$, $\mu$ and dimensionless closure, a multiplicative change in $K U_0^a$ changes $V$ and $c$ proportionally but does not change the shape. For a one-phase law with constant properties and $K\propto\Delta T=T_\infty-T_f$, this gives $V\propto\Delta T\,U_0^a$ at fixed wavelength. The exact potential-age model exhibits the corresponding invariance through $V=B\mavg{f}_p$; the separated exponential model likewise has a prescribed normalised melting distribution, but its dimensional normalisation is not validated here.

In practice, varying $U_0$ or $\Delta T$ may also change the wavelength, kinematic ratio, separation geometry and ice-side flux. If, independently of the shape theory, one assumes a fixed wall-unit wavelength $\lambda u_*/\nu$ and fixed $u_*/U_0$, where $u_*$ is the friction velocity and $\nu$ the kinematic viscosity, the characteristic velocity scale becomes proportional to $\Delta T\,U_0^{a+b}$. The three local exponent pairs used here have $a+b=1$. Hence, even different local laws can yield the same near-linear dependence of the characteristic melt rate on stream speed under those assumptions. The equilibrium morphology provides a complementary test that bulk melting measurements alone cannot supply.

The potential solution also supplies a reference pressure distribution, but attached inviscid periodic flow cannot predict the dissipative drag associated with developed scallops \citep{Bushuk2019}. Predicting absolute roughness, melting and drag from imposed flow and thermal conditions would require independent wavelength and migration selection and momentum and thermal closures. Such a coupled model is beyond the present shape problem.

\subsection{Scope and outlook}
The main comparisons concern along-flow sections of three-dimensional freshwater scallops, with a prescribed wavelength, measured kinematic ratio and idealised separation. The seven equilibrium traces belong to one experiment; the colder-bed case is a secondary reference and the developing and adjusting cases are not equilibria. The one-phase approximation, small-slope outer response in the separation model and prescribed thermal renewal limit extrapolation. In particular, a realistic high-Prandtl-number boundary layer has a history-dependent transfer law governed by near-wall shear \citep{Lighthill1950}. Testing an improved closure requires co-located velocity, temperature and interfacial flux fields across independent flow and thermal conditions. The simulations of \citet{Perissutti2024,Perissutti2025} provide a possible route to such tests.

\section{Conclusions}\label{sec:conclusion}
A periodic RH formulation has been developed for shape-preserving, translating and receding ice interfaces at prescribed wavelength and recession-to-migration ratio. The principal findings are as follows.

First, the travelling-wave Stefan condition fixes the phase of each vertical melting harmonic relative to elevation and requires equal integrated melting deficit and excess on the lee and rising faces. Together with the potential-flow relation it yields an explicit small-slope solution and, for a speed-linear prescribed potential-age law, an exact finite-slope solution. The inverse formulation specifies the projected net flux required by an observed shape without prescribing its turbulent origin.

Second, a reduced separation model reproduces the observed lee-steepened asymmetry in place of the steeper rising face predicted by the attached examples. For the $\Rey^{2/3}$ transfer scaling, it reduces elevation RMS error by 65--78\% relative to the corresponding attached model for the two tested regularisations. The face balances identify the stronger lee-face melting deficit, rather than a substantial change in mean rising-face melting, as the principal geometric mechanism.

Third, the local melting maximum remains too close to reattachment. The exact spectral relation between elevation and melting explains why accurate morphology need not imply accurate local transfer, and the inverse analysis requires projected net-flux fluctuations of 51--55\% of the mean. Passive smoothing or a simple downstream delay of the original thermal source does not resolve the discrepancy within the tested models.

The central implication is that an adequate thermal closure must satisfy two distinct requirements: it must redistribute the correct amount of melting between the scallop faces and place that melting appropriately within each face. The forward and inverse RH formulations offer complementary ways to test these requirements without resolving the entire turbulent flow.

\paragraph{Acknowledgements.} ChatGPT (OpenAI, \url{https://chatgpt.com/}; December 2026, including GPT-6.2 for the final editorial revision) was used to assist with manuscript drafting and revision, analytical exploration, numerical implementation, digitisation and figure preparation.
\paragraph{Data availability.} The experimental profiles are digitised from figures 3 and 10 of \citet{Bushuk2019}. The digitised coordinates, numerical solvers and analysis scripts supporting the present results are included in the accompanying reproducibility files. No new experimental or direct numerical simulation data are reported.

\ifJFMmodern\begin{appen}\else\appendix\fi
\section{Numerical and analytical checks}\label{app:checks}
For the linear solution, $\Hilb_q$ is represented by $-\miunit\msgn n$ on the nonzero Fourier modes, and integration to obtain $H$ by division by $2\upi\miunit n$. The zero mode of the height is arbitrary and is set to zero. The analytical expressions \eqref{eq:closedSlope}--\eqref{eq:closedH} follow by differentiating the Clausen series, $\Clausen'(\xi)=-\log(2\sin(\xi/2))$. For smooth regularised ages we use $2^{14}$ equally spaced points; the angular cut-off fixes the narrowest resolved region. The exact solution uses the same discrete transform but integrates $X_p-1$ and $Y_p$ separately in potential space and adds the term $p$ to $X$. For the cosine example, a single positive Fourier harmonic of $D-1$ is retained; the resulting explicit parametrisation verifies the finite-slope normalisation without requiring collocation. For the separated model the midpoint collocation, explicit Jacobian and scalar root search are given in the companion code. The numerical admissibility check is discrete: small errors within several grid cells of reattachment are tolerated. The discontinuous closure and imposed geometry make the high-wavenumber response sensitive to resolution and regularisation. The results are reported to two or three significant figures.

\par The profile coordinates are extracted from the published vector traces by calibrating against the labelled axes (0.4406 and 1.747 PDF points per mm horizontally and vertically, respectively, for figure 3(c) of \citealp{Bushuk2019}). For the inverse calculation \eqref{eq:invmap}, the map residual is evaluated on the full uniform potential grid. Differentiation gives $X_p=1+\partial_p(X-p)$ and $Y_p=\partial_pY$. The identity $f_{\mathrm{req}}=X_p(1+s/\mu)$ is satisfied to round-off. Fourier fit degree is varied independently of the map grid; the choice $m=3$ balances periodic fitting and sensitivity to harmonics. The numerical map and all reported metrics are generated by \texttt{inverse\_diagnostic.py}.

For the nonlocal continuation let $\alpha=\exp[-1/(N\ell_T)]$, $\beta_c=\sqrt{\alpha}$, and let $S$ be the periodic one-cell upstream shift. Exact exponential integration over each piecewise-constant cell, sampled at its midpoint, yields the discrete convolution operator
\begin{equation}
 T_N=(1-\beta_c)I+\beta_c(1-\alpha)S(I-\alpha S)^{-1}.
 \label{eq:discrete}
\end{equation}
Its weights are non-negative, its mean response is unity, and the zero-length limit is the identity. The fixed-point residual is $s-\mu(T_N \mathcal M_0[s]-1)$, evaluated using FFTs. The numerical solve uses a Krylov root method, and a separate scalar bracketing search for the bubble aspect-five condition. Pure spatial shifts are implemented by Fourier phase factors; discontinuous local input is resolved on a periodic grid, and geometric checks are therefore indispensable. The supplied scripts and CSV files record the branch continuations, profile errors and numerical checks.

\section{Relation to flat-interface instability}\label{sec:phase}

For a small sinusoidal disturbance of a flat wall, the growth and migration rates have a different relationship with flux. Write $\eta'=\operatorname{Re}\{\hat h\exp(\miunit kx+\omega t)\}$, $k>0$, and $Q_w'=Q_{w0}\operatorname{Re}\{\mathcal Q(k)\hat h\exp(\miunit kx+\omega t)\}$, where $\mathcal Q$ is the complex heat-flux response per unit displacement. The base ice is a slab of thickness $d$ on a constant-temperature plate with steady ice-side flux $Q_{i0}$. With quasi-static ice conduction, linearising the isothermal interfacial condition yields $\widehat{Q_i'}=-Q_{i0}|k|\coth(|k|d)\hat h$. Substitution into the Stefan balance gives
\begin{equation}
 \omega=-\frac{Q_{w0}}{\rho_i L_f}\left[\mathcal Q(k)+G|k|\coth(|k|d)\right],\qquad G=\frac{Q_{i0}}{Q_{w0}} .
 \label{eq:disp}
\end{equation}
The migration speed is $-\operatorname{Im}\omega/k$. This is the transfer-response form of the stability criterion used by \citet{Gilpin1980}. For growth one needs $\operatorname{Re}\mathcal Q<-G|k|\coth(|k|d)$, and for downstream migration $\operatorname{Im}\mathcal Q>0$. For $G=0$ these are the phase-quadrant conditions for a transfer response in the second quadrant. With $\mathcal Q=a|k|$ from \eqref{eq:potential} and a uniform local thermal age, the potential-flow response is strictly stabilising and has no propagation term. Thus the prescribed thermal forcing of \S\,\ref{sec:linear} cannot itself constitute a self-excited instability model. Equation \eqref{eq:residual} describes precisely the correction to the attached response required at a travelling equilibrium in the one-phase, small-slope limit. The missing in-phase and quadrature parts are what any closure for the turbulent boundary layer must supply.

\citet{Gilpin1980} inferred the transfer phase from small-amplitude sinusoidal tests on ice, including upstream migration at sufficiently small wavenumbers and downstream migration at larger wavenumbers. Their most-amplified wall-unit wavenumbers ranged from about 0.00105 to 0.00205 over the tested conduction parameters, corresponding to $\lambda u_*/\nu\simeq 3000$--6000. They observed flow separation as the disturbances became finite and a different ripple geometry thereafter. \citet{Bushuk2019} report $\lambda u_*/\nu=2600$--3400 for their developed scallops. Although these ranges are broadly consistent with viscous scaling, their agreement does not prove that the equilibrium shape or its wavelength is set exclusively at onset. The present periodic RH equation contains no shear-layer thickness, viscous length or scalar-relaxation length unless introduced into the forcing; it consequently cannot choose a wavenumber. It also does not fix $\mu$. Those are independent selection problems requiring further dynamics.

For comparison, the Exner equation $(1-\mathcal P)\partial_t\eta=-\partial_x Q_s$ for a mobile bed contains an additional derivative of the sediment flux, hence a further factor $\miunit k$ in its linear response. Although a sediment relaxation length and the proposed thermal transport length both give complex response factors of the form $(1+\miunit k L)^{-1}$, their instability phase conditions are not identical \citep{Fourriere2010,Charru2013}.

\ifJFMmodern\end{appen}\fi
\begingroup
\setlength{\bibsep}{2pt}

\endgroup
\end{document}